\documentclass[11pt,a4paper]{article}
\date{}
\usepackage{amsmath,amsthm,amssymb}
\usepackage{graphicx}

\newtheorem*{t1}{Theorem 1}
\newtheorem*{t2}{Theorem 2}
\newtheorem*{t3}{Theorem 3}
\newtheorem*{t4}{Theorem 4}
\newtheorem*{t5}{Theorem 5}
\newtheorem*{t6}{Theorem 6}
\newtheorem*{t7}{Theorem 7}
\newtheorem*{t8}{Theorem 8}
\newtheorem*{t9}{Theorem 9}
\newtheorem*{t10}{Theorem 10}
\newtheorem*{t11}{Theorem 11}
\newtheorem*{t12}{Theorem 12}
\newtheorem*{t13}{Theorem 13}
\newtheorem*{t14}{Theorem 14}

\begin{document}

\markboth{Ch. Dangalchev}
{Closeness of Complementary Prizm Graphs}

\title{Closeness of Complementary Prism Graphs}

\author{Chavdar Dangalchev 
\\ dangalchev@hotmail.com
\\ Institute of Mathematics and Informatics
\\  Bulgarian Academy of Sciences.}

\maketitle

\begin{abstract}

Closeness centrality is a well-studied characteristic of networks.
Residual closeness is one of the most sensitive measure of graphs robustness. 
Additional closeness is a measure of growth potentials of networks.
In this article we calculate the closeness,  residual closeness,
and additional closeness of complementary prism graphs.


\end{abstract}

\section{Introduction}

The analysis of complex networks is an important subject in different real life areas -
chemistry, transportation, social network analysis etc. 
It has two main components - growth and stability (vulnerability).  The residual closeness is the minimal closeness of the graph, 
received after deleting a link or a vertex. The additional closeness  is the maximal closeness after adding a new link to a graph. 

A new definition of closeness for a simple undirected graph was introduced by Dangalchev [1]:
\begin{equation}
\label{eq1}
C(G)=\sum\limits_i  \sum\limits_{j\ne i} 2^{-d(i,j)}, 
\end{equation}
where $d(i,j)$ is the distance between vertices $i$ and $j$. 
Some of the advantages of the above definition are that it is convenient for creating formulae for graph operations and it can be used for disconnected graphs.

Let $(p,q)$  be a link of graph  $G$ and graph  $G_{p,q}$  be the graph, constructed by removing link 
$(p,q)$  from graph  $G$. 
The distance between vertices
$i$   and $j$  in  graph  $G_{p,q}$ is $d' (i,j)$.
Using distances $d'(i,j)$ instead of $d(i,j)$ in the above formula, we can calculate the closeness of graph $G_{p,q}$.
The residual closeness $R$ is defined in [1] as:
\begin{equation}
\label{eq2}
R(G)={\min_{p,q} \{ C(G_{p,q}) \}  }.
\end{equation}
The residual closeness shows the links, critical for the existence  of networks. 

Let $p$ and $q$  be two nonadjacent vertices of graph  $G$ and graph  $G_{p,q}$  be the graph, constructed by adding  
link $(p,q)$ to graph  $G$. 
The distance between vertices
$i$   and $j$  in  graph  $G_{p,q}$ is $d" (i,j)$.
Using distances $d"(i,j)$ instead of $d(i,j)$ in formula (1), we can calculate the closeness of graph $G_{p,q}$.
The additional closeness $A$ of graph $G$ is defined in [2] as:
\begin{equation}
\label{eq3}
A(G)={\max_{p,q} \{ C(G_{p,q}) \}  }.
\end{equation}
The additional closeness shows the line we must build in the transportation network to decrease the distances the most.

Complementary prism $G \overline{G}$ of a graph $G$ is created by adding to graph $G$  its complement graph  $\overline{G}$,
and then adding the links between the corresponding vertices. The closeness of the vertices of complementary prism graph, 
using the classical definition of closeness, is calculated in [3].

In section 3 we calculate the closeness of the Cartesian product of graph $G \square K_2$.
In section 4  we will calculate the closeness of complementary prism graph, using definition  (1).
The closeness, the residual closeness, and the additional closeness of different basic graphs (complete, star, path, and cycle graphs)
will be calculated in sections 5, 6, 7, and 8.

\section{Previous results}

In [1] is proven that
the closeness of complete graph $K_n$ is: 
\begin{equation}
\label{eq4}
C(K_n ) =n(n-1) / 2,
\end{equation}
the closeness of star graph $S_n$ is:
\begin{equation}
\label{eq5}
C(S_n ) = (n+2)(n-1) / 4,
\end{equation}
and the closeness of path graph $P_n$ is:
\begin{equation}
\label{eq6}
C(P_n ) = 2n - 4 + 2^{2-n}. 
\end{equation}

The closeness of the cycle graph $C_n$, proven in [1] and [4] is: 
\begin{equation}
\label{eq7}
C(C_{n+1}) = \left \{
  \begin{array}{lr}
     4p(1-3 \cdot 2^{-p-1} ),   \quad when \  n = 2p-1,\\
     2(2p+1)(1-2^{-p} ) ,     \quad when \ n = 2p.
  \end{array}
\right .
\end{equation}

Other result for closeness,  residual closeness, and additional closeness of graphs 
can be found in [5-23].

\section{Closeness of Cartesian product $G \square K_2$}
Before calculating the closeness of complementary prism graphs $G \overline{G}$  we will 
calculate the closeness of a graph similar in creation to it - the Cartesian product of graphs $G$ and $K_2$, where $K_2$ is a complete graph with two vertices.
Let  graph $G$ have  $n$ vertices  $V =\{ v: 1, 2,.., n \}$ and $|E|$ links (edges): $E = \{ (u,v): u,v \in V  \}$). 
Let us take another copy of $G$ ($G_2$) with vertices  $V_2 =\{ v: n+1, n+2,.., 2n \}$ and $|E_2|$ links: $E_2 = \{ (u+n,v+n): (u,v) \in E  \}$). 
Let us connect each vertex of graph $G$ to its corresponding vertex of graph $G_2$ by adding  $n$ new links $(k,k+n)$, where $k = \{1,2,..,n\}$.  

Through this process, we obtain the Cartesian product $G \square K_2$,
, which can be viewed as a two-copy prism graph $GG$ 
containing $2n$  vertices and $2|E| +n$ links.
We can now prove the following:

\begin{t1}
The closeness of the Cartesian product   $G \square K_2$ is:
\begin{equation}
\label{eq8}
C(G \square K_2) = 3C(G) +n.
\end{equation}
\end{t1}
\begin{proof} 
Using definition (1):
\begin{align}
\begin{split}\label{}
 C ( G \square K_2 )  &   =
\sum\limits_{i=1}^n {\sum\limits_{j=1, j \ne i}^n {2^{-d(i,j)}} } +
\sum\limits_{i=1}^n {\sum\limits_{j=1}^n {2^{-d(i,n+j)}} } +
\nonumber 
 \\  &  \quad   + \sum\limits_{i=1}^n {\sum\limits_{j=1}^n {2^{-d(n+i,j)}} } +
\sum\limits_{i=1}^n {\sum\limits_{j=1, j \ne i}^n {2^{-d(n+i,n+j)}} }
 \\  & =  C(G) + \sum\limits_{i=1}^n {\left ( 2^{-1} 
+ \frac{1}{2}  \sum\limits_{j=1, j \ne i}^n {2^{-d(n+i,n+j)}}  \right ) }
 \\  &  \quad   + \sum\limits_{i=1}^{n} {\left (2^{-1} +
 \frac{1}{2}  \sum\limits_{j=1, j \ne i}^n {2^{-d(i,j)}}  \right )}  + C(G)
 \\  & = C(G) + \frac{n}{2} +\frac{C(G)}{2}  + \frac{n}{2} + \frac{C(G)}{2} + C(G) = 3C(G) + n,
\end{split}
\end{align}
which proves the Theorem.
\end{proof} 
 
We include the closeness calculation for the Cartesian product $G \square K_2$ here because its construction resembles that of the complementary prism graph, illustrating how much easier it is to compute than the closeness derived in the next section.

\section{Closeness of complementary prism graphs}
Let  graph $G$ have  $n$ vertices  $V =\{ v: 1, 2,.., n \}$ and $|E|$ links:  
$E = \{ (u,v): u,v \in V  \}$). 
Let the complementary graph  $\overline{G}$ have  vertices  $\overline V =\{ \overline v : n+1, n+2,.., 2n \}$ and
 $|\overline E|= n(n-1) / 2 - |E|$ links.
Graph $G \overline G$ has $2n$ vertices and $n(n+1) / 2$ links.

Let us denote by $N_k(u)= \{ v  \in V: d(u,v)=k \}$ the neighborhood of $u \in V$ at distance $k$.
The graph $G$ neighborhood at distance $k$ is:
\[
N_k(G)= \sum\limits_{u \in V} N_k(u).
\]
In a similar way we define $N_k(\overline u)$ and $N_k(\overline G)$.
Now we can prove:

\begin{t2}
The closeness of complementary prism graph $G \overline{G}$ is:
\begin{equation}
\label{eq9}
C(G \overline{G})= \frac {1}{8}  \sum\limits_{u \in V} |N_2(u)|  
+ \frac {1}{8}  \sum\limits_{\overline u \in \overline V}  |N_2(\overline u)|
+  \frac {9n^2 - n }{8}. 
\end{equation}
\end{t2}
\begin{proof} 

For every pair $u \in V$ and $\overline v\in \overline V$ the distance in $G \overline{G}$ could be
1, if $\overline v=\overline u$ or  2 otherwise. In the last case the shortest distance is:
\[
d(u,\overline v)= d(u, v)+ d( v, \overline v)=2,  \quad  if  \quad  d(u,v)=1,
\]
\[
d(u, \overline v)= d(u, \overline u)+ d( \overline u , \overline v)=2,  \quad  if  \quad  d(u,v)>1.
\]

For every pair $u, v \in V$ the distance in $G \overline{G}$ could be:
1, if $v \in N_1(u)$, 2, if $v \in N_2(u)$, or  3, if $d(u,v) > 2$.
In the last case the shortest distance is:
\[
d(u,v)= d(u,\overline u)+ d(\overline u, \overline v)+ d(\overline  v,v)=3.
\]

We can calculate the closeness of vertex $u \in V$ within $G \overline{G}$:
\begin{align}
\begin{split}
\label{}
C(u)  & = \sum\limits_{v \in V,v \ne u}  2^{-d(u,v)}
+ \sum\limits_{\overline v \in \overline V} 2^{-d(u,\overline v)}
\nonumber 
 \\&  = \sum\limits_{v \in N_1(u)}  2^{-1} +  \sum\limits_{v \in N_2(u)}  2^{-2} + \sum\limits_{d(u,v)>2}  2^{-3}  
+ \sum\limits_{u,\overline u} 2^{-1} 
+ \sum\limits_{u \neq v, \overline v} 2^{-2}
 \\&  = \frac {1}{2} |N_1(u)| +  \frac {1}{4} |N_2(u)|+  \frac {1}{8} (n-1-|N_1(u)|-|N_2(u)|) 
+ \frac {1}{2} + \frac {1}{4} (n-1)
 \\&  = \frac {1}{8}  \left ( 3|N_1(u)| + |N_2(u)| +  3n+1  \right).
\end{split}
\end{align}

To calculate the closeness of all vertices $u \in V$ within $G \overline{G}$ we add the closeness of the $n$ vertices $u \in V$:
\begin{align}
\begin{split}
\label{}
C(u \in V)  & = \sum\limits_{u \in V} C(u) = \frac {1}{8}  \sum\limits_{u \in V}  \left ( 3|N_1(u)| + |N_2(u)| +  3n+1  \right)
\nonumber 
 \\&  = \frac {3}{8}  \sum\limits_{u \in V} |N_1(u)|  +  \frac {1}{8}  \sum\limits_{u \in V} |N_2(u)|  +  \frac {3n^2 +n}{8}  
 \\&  = \frac {1}{8}  \sum\limits_{u \in V} |N_2(u)|  +  \frac {3n^2 +n + 6  |E| }{8}  
\end{split}
\end{align}

Using the symmetry between  $G$ and $\overline{G}$ we calculate the closeness of all 
complementary vertices:
\begin{align}
\begin{split}
\label{}
C(\overline u \in \overline V)  & =  \frac {1}{8}  \sum\limits_{\overline u \in \overline V}  \left ( 3|N_1(\overline u)| +
 |N_2(\overline u)| +  3n+1  \right)
\nonumber 
 \\&  = \frac {3}{8} \left  (n(n-1) - 2 |E| \right )
+  \frac {1}{8}  \sum\limits_{\overline u \in \overline V}  |N_2(\overline u)|
+  \frac {3n^2 +n }{8}  
 \\&  = \frac {1}{8}  \sum\limits_{\overline u \in \overline V}  |N_2(\overline u)|
+  \frac {6n^2  -2n - 6 |E| }{8}  
\end{split}
\end{align}

Finally the total closeness of graph $G \overline{G}$ is:
\begin{align}
\begin{split}
\label{}
C( C \overline G)  & = \frac {1}{8}  \sum\limits_{u \in V} |N_2(u)|  +  \frac {3n^2 +n + 6  |E| }{8} 
+ \frac {1}{8}  \sum\limits_{\overline u \in \overline V}  |N_2(\overline u)|
+  \frac {6n^2  -2n - 6 |E| }{8}  
\nonumber 
 \\&  =  \frac {1}{8}  \sum\limits_{u \in V} |N_2(u)|  
+ \frac {1}{8}  \sum\limits_{\overline u \in \overline V}  |N_2(\overline u)|
+  \frac {9n^2 - n }{8}. 
\end{split}
\end{align}
which finishes the proof.
\end{proof}  

We can see the closeness of graph $G \overline{G}$ does not depend directly on the number of links - it depends on the  number of vertices at distance $2$.

\section{Complete graphs}

In this section we will calculate the  closeness,  residual closeness,
and additional closeness  of the complementary prism graph
of complete graphs. 

The number of vertices at distance $2$ in complete graph
$K_n$ is $0$ - all the vertices are at distance $1$.  The complementary graph has
no links. Using Theorem 2 we receive:
\begin{t3}
The closeness of complementary prism graph of complete graphs $K_n \overline{K_n}$ is:
\begin{equation}
\label{eq10}
C(K_n \overline{K_n}) = (9n^2 - n) / 8. 
\end{equation}
\end{t3}
The complementary prism graph of complete graph $K_n$ is a thorn graph.
Using formula (5) of [5] and formula (4) for the closeness of complete graphs
we receive the same result:
\[
C(T(K_n)) = 9 C(K_n)  / 4+ n = 9n(n-1) / 8+n=(9n^2 - n ) / 8. 
\]

Deleting any  link $(p,q)$ from graph $K_n$ ($p,q \in K_n$) will decrease the 
closeness of $K_n \overline{Kn}$ with $0.5$ - distance  $d(p,q)$ is changed from $1$ to $2$. All other distances are the same.
Deleting  link $(1,n+1)$ will make vertex  $n+1$ isolated. The closeness of vertex  $n+1$
within graph $K_n \overline{Kn}$ is:
\begin{align}
\begin{split}
\label{}
C(n+1)  & = 2^{-d(n+1,1)} + \sum\limits_{i=2}^n  2^{-d(n+1,i)}
+ \sum\limits_{i=n+2}^{2n} 2^{-d(n+1,i)}
\nonumber 
 \\&  =  0.5 + (n-1)/ 4 + (n-1)/ 8 = (3n+1) / 8.
\end{split}
\end{align}
Deleting link $(1,n+1)$ will decrease the closeness with more than $0.5$:
\[
 C(K_n \overline{K_n}) - 2C(n+1) = (9n^2 - n) / 8 -  (6n+2) / 8.
\]
We receive:
\begin{t4}
The residual closeness of graph $K_n \overline{Kn}$ is:
\begin{equation}
\label{eq11}
R(K_n \overline{K_n}) =  (9n^2 - 7n -2) / 8. 
\end{equation}
\end{t4}

Adding link $(1,n+2)$ to  graph $K_n \overline{Kn}$ will decrease distance
$d(1,n+2)$ from $2$ to $1$ or increase the closeness with $2(0.5-0.25)=0.5$.
All other distances remain the same.

Adding link $(n+1,n+2)$  will decrease distance
$d(1,n+2)$ from $3$ to $1$ or increase the closeness with $2(0.5-0.125)=0.75$.
We receive:

\begin{t5}
The additional closeness of graph $K_n \overline{Kn}$ is:
\begin{equation}
\label{eq12}
A(K_n \overline{K_n}) = (9n^2 - n ) / 8+ 0.75 = (9n^2 - n +6) / 8. 
\end{equation}
\end{t5}

\section{Star graphs}

In this section we will calculate the closeness,  residual closeness,
and additional closeness  of the complementary prism graph
of star graphs.  

\setlength{\unitlength}{.45in}
\begin{picture}(11,5)(-0.0,-1.5)
\linethickness{0.7pt}

\put(3.5,0){\circle{0.08}}
\put(4.5,1){\circle{0.08}}
\put(5.5,1){\circle{0.08}}
\put(6.5,0){\circle{0.08}}

\put(3.5,2){\circle{0.08}}
\put(4.5,3){\circle{0.08}}
\put(5.5,3){\circle{0.08}}
\put(6.5,2){\circle{0.08}}

\linethickness{0.6pt}
\put(3.5,0){\line(1,0){3}}
\put(4.5,1){\line(2,-1){2}}
\put(5.5,1){\line(1,-1){1}}

\put(3.5,0){\line(0,1){2}}
\put(4.5,1){\line(0,1){2}}
\put(5.5,1){\line(0,1){2}}
\put(6.5,0){\line(0,1){2}}

\put(3.5,2){\line(1,1){1}}
\put(3.5,2){\line(2,1){2}}
\put(4.5,3){\line(1,0){1}}

\put(6.5,-0.3){\makebox(0,0){$1$}}
\put(3.5,-0.3){\makebox(0,0){$2$}}
\put(4.2,1.1){\makebox(0,0){$3$}}
\put(5.2,1.1){\makebox(0,0){$4$}}

\put(6.2,2){\makebox(0,0){$5$}}
\put(3.2,2){\makebox(0,0){$6$}}
\put(4.2,3){\makebox(0,0){$7$}}
\put(5.8,3){\makebox(0,0){$8$}}

\put(5.1,-0.9){\makebox(0,0){Fig. 1: Graph $S_4 \overline {S_4}$}}
\end{picture}

Let the center of star graph $S_n$   ($n \ge 3$)  be vertex  $1 \in V$ (see Fig.1).
The vertices at distance $2$ in star graph $S_n$ are all pairs of leaves vertices
 (vertices $2$, $3$, and $4$ in Fig.1) -
their total number is  $(n-1)(n-2)$.  The complementary graph $\overline {S_n}$ has
one isolated vertex (vertex $5$ in Fig.1) and complete graph  $K_{n-1}$  (vertices $6$, $7$, and $8$ in Fig.1). 
There are no vertices at distance $2$. Using Theorem 2 we receive:
\begin{t6}
The closeness of  complementary prism graph  $S_n \overline {S_n}$ is:
\begin{equation}
\label{eq13}
C(S_n \overline{S_n}) = (n-1)(n-2) / 8 + (9n^2 - n) / 8 = 
(5n^2 - 2n +1) / 4. 
\end{equation}
\end{t6}

Deleting link $(1,n+1)$ will create an isolated vertex $n+1$. The distances of vertex $n+1$
within graph $S_n \overline {S_n}$ are:  $1$ to the center,  $2$ to 
$n-1$ leaves, and $3$ to the $n-1$ other vertices.
The closeness of vertex $n+1$  within graph
 $S_n \overline {S_n}$ is:
\[
C(n+1) = 2^{-1} +(n-1)2^{-2}+  (n-1) 2^{-3}= (3n+1)2^{-3}. 
\]
The difference in closeness is $\Delta C = 2 C(n+1) = (3n+1) / 4$.

Deleting link $(1,2)$ changes distances:
$d(1,2)$ from $1$ to $4$,
$d(2,n+1)$ from $2$ to $5$,
$d(1,n+2)$ from $2$ to $3$,
$d(n+1,n+2)$ from $3$ to $4$, and
$n-2$ distances  $d(2,k)$, where $k = \{3,..,n \}$   from $2$ to $3$.
\noindent The difference $\Delta C$ is:
\begin{align}
\begin{split}
\label{}
\Delta C  & = 2 \left( 2^{-1} - 2^{-4} \right ) + 
2 \left(2^{-2} - 2^{-5} \right ) + 
 2 \left(2^{-2} - 2^{-3} \right ) 
\nonumber 
 \\&  \quad   + 2 \left(2^{-3} - 2^{-4} \right ) 
+ 2 (n-2) \left(2^{-2} - 2^{-3}\right )  
 \\&  = 2^{-4} \left( 14 +7 +4+ 2+(4n-8)  \right )  
= (4n+19) / 16.
\end{split}
\end{align}

Deleting link $(2,n+2)$ changes distances: 
$d(2,n+2)$ from $1$ to $4$,
$d(n+2,n+1)$ from $3$ to $4$
$d(n+2,1)$ from $2$ to $3$, and 
$n-2$ distances $d(2,k)$, where  $k= \{n+3,..,2n\}$ from $2$ to $3$.
The difference in closeness $\Delta C$ is:
\begin{align}
\begin{split}
\label{}
\Delta C  & = 2 \left( 2^{-1} - 2^{-4} \right ) + 
2 \left(2^{-3} - 2^{-4} \right ) + 
 2(n-1) \left(2^{-2} - 2^{-3} \right ) 
\nonumber 
 \\&  = 2^{-3} \left(7 + 1 + 2n - 2)  \right )  
= (n+3) / 4.
\end{split}
\end{align}

Deleting link $(n+2,n+3)$ will change the distance between vertices  $n+2$  and
$n+3$ from $1$ to $2$.  All other distances are the same - $\Delta C = 0.5$.

Deleting link $(1,n+1)$ provides biggest decrement in closeness:
\begin{t7}
The residual closeness of $S_n \overline{S_n}$ is:
\begin{equation}
\label{eq14}
R(S_n \overline{S_n}) = C(S_n \overline{S_n}) -  (3n+1) / 4 = 
(5n^2 - 5n) / 4. 
\end{equation}
\end{t7}

Adding link $(1,n+k)$, $1<k\le n$ to  graph $S_n \overline{S_n}$ will decrease distance
$d(1,n+k)$ from $2$ to $1$ and  distance
$d(n+1,n+k)$ from $3$ to $2$.
All other distances remain the same.
The difference in closeness $\Delta C$ is:
\[
\Delta C =  2 \left(2^{-1} - 2^{-2} \right )+
 2 \left( 2^{-2} - 2^{-3}  \right ) =  0.75.
\]
Adding link $(n+1,k)$, $1<k\le n$  will decrease distance
$d(n+1,k)$ from $2$ to $1$ and  distance
$d(n+1,n+k)$ from $3$ to $2$.
All other distances remain the same.
The difference in closeness is again $\Delta C= 0.75$.

Adding link $(n+1,k+n)$, $1<k\le n$ will decrease distance
$d(n+1,k+n)$ from $3$ to $1$ and  the $n-2$ distances
$d(n+1,n+p)$, $1<p\le n$, $p \ne k$  from $3$ to $2$.
All other distances remain the same.
The difference in closeness $\Delta C$ is:
\[
\Delta C =  2 \left(2^{-1} - 2^{-3} \right )+
 2 (n-2) \left( 2^{-2} - 2^{-3}  \right ) =  (n+1) / 4.
\]

Adding link $(p,q)$, $1<p,q\le n$, $p \ne q$
will decrease distance
$d(p,q)$ from $2$ to $1$.
The difference in closeness  is $\Delta C = 0.5$.

Adding link $(p,n+q)$, $p \ne q$, $1<p,q\le n$ 
will decrease distance
$d(p,n+q)$ from $2$ to $1$.
The difference in closeness is again $\Delta C = 0.5$.

Adding link $(n+1,k+n)$ gives the biggest increment in closeness.
\begin{t8}
The additional closeness of graph $S_n \overline{Sn}$ is:
\begin{equation}
\label{eq15}
A(S_n \overline{Sn}) = C(S_n \overline{Sn})+ (n+1) / 4 =
(5n^2 - n +2) / 4. 
\end{equation}
\end{t8}

\section{Path graphs}

  The path graph with $n = 2$ vertices is in fact a
complete graph ($P_2 = K_2$). We will calculate the closeness,  residual closeness,
and additional closeness  of the complementary prism graph of path graphs $P_n$,  $n \ge 3$:
\begin{t9}
The closeness of complementary prism graph $P_n \overline{P_n}$ is:
\begin{equation}
\label{eq16}
C(P_n \overline{P_n}) = \left \{
  \begin{array}{lr}
     (9n^2+n-4) / 8 = 10,  \quad if \quad n =3,\\
    (9n^2+n) / 8 = 18.5, \quad if \quad n = 4,\\
    (9n^2 + 3n -6) / 8, \quad if \quad  n \ge 5.\\
  \end{array}
\right .
\end{equation}
\end{t9}
\begin{proof} 
When $n \ge 4$ the two end vertices of path graph $P_n$ and the two vertices next to them have only one vertex at distance $2$, all other vertices have two vertices each at distance $2$. Hence the number of vertices at distance  $2$  in path graph  $P_n$  is  $2n-4$. The number of vertices at distance  $2$  in graph  $P_3$ is $2$  - the formula is also correct  for graph $P_3$ .

Complementary graph $\overline P_3$ has no vertices at distance $2$:
\[
C(P_3 \overline{P_3}) = (2n-4) / 8  + (9n^2 - n) / 8= (9n^2+n-4)/ 8 = 10. 
\]

Complementary graph $\overline P_4$ has $4$ vertices at distance $2$:
\[
C(P_4 \overline{P_4}) = (2n-4) / 8   + 4 / 8   +  (9n^2 - n) / 8 =  (9n^2 + n) / 8 = 18.5
\]

In complementary graph $\overline P_n, n>4$ every vertex is connecting every other vertex 
except if their corresponding vertices are neighbors in $P_n$ - in this case they are at distance $2$.
Every vertex of $P_n$ has $2$ neighbors, except the end vertices - they have $1$.
The total number of vertices at distance $2$ in graph $\overline P_n$ is $2n-2$.
 Using Theorem 2, $n \ge 5$, we receive:
\[
C(P_n \overline{P_n}) =  (2n-4) / 8   +  (2n-2) / 8  +   (9n^2 - n) / 8 =  (9n^2 + 3n - 6) / 8, 
\]
and this finishes the proof.
\end{proof} 

To find the residual closeness we must compare all the closenesses 
received by removing a link. In Appendix A is proven:
\begin{t10}
The residual closeness of graph $P_n \overline{P_n}$  is:
\begin{equation}
\label{eq17}
R(P_n \overline{P_n}) = \left \{
  \begin{array}{lr}
     C(P_3 \overline{P_3}) - 2.5 = 7.5,  \quad if \quad n =3,\\
     C(P_4 \overline{P_4}) - 15 /8 = 16.625, \quad if \quad n = 4,\\
     C(P_n \overline{P_n}) - (3n +1) / 8 = (9n^2  -7) / 8, \quad if \quad  n \ge 5.\\
  \end{array}
\right .
\end{equation}
\end{t10}
When $n=3$, deleting link $(2, n+2)$  isolates vertex $n+2$ and causes the greatest reduction in closeness.
The residual closeness when $n=4$ is achieved by
deleting link $(2, 3)$ or link $(n+1, n+4)$.
The biggest decrement in closeness when $n \ge 5$
is received when deleting links $(1,n+1)$ or $(n,2n)$.

To find the additional closeness we must compare all the closenesses 
received by adding a link. In Appendix B is proven:
\begin{t11}
The additional closeness of $P_n \overline{P_n}$ is:
\begin{equation}
\label{eq18}
A(P_n \overline{P_n}) = \left \{
  \begin{array}{lr}
     C(P_3 \overline{P_3}) + 1 = 11,  \quad if \quad n =3,\\
     C(P_4 \overline{P_4}) + 0.75 = 19.25,  \quad if \quad n =4,\\
     C(P_5 \overline{P_5}) + 1.25 = 30.5,  \quad if \quad n =5,\\
     C(P_6 \overline{P_6}) + 1.5 = 43.5,  \quad if \quad n =6,\\
     C(P_n \overline{P_n}) + 1.75 = (9n^2 + 3n + 8) / 8,  \quad if \quad n \ge 7.\\
  \end{array}
\right .
\end{equation}
\end{t11}
Adding link $(n+1, n+2)$ gives the additional closeness when $n=3$.

When $n=4$ the additional closeness is given by adding link $(1, 3)$.

When $n=5$ the additional closeness is given by adding link $(1, 5)$.

When $n=6$ the additional closeness is given by adding link $(1, 5)$.

When $n\ge 7$ the additional closeness is given by adding link $(2, 6)$.

\section{Cycle graphs}

In this section we will calculate the closeness,  residual closeness,
and additional closeness  of the complementary prism graph
of cycle graphs $C_n$,  $n \ge 4$.  The cycle graph $C_3$ is in fact the
complete graph $K_3$.

The number of vertices at distance $2$ in cycle graph
$C_4$ is $4$ - for each vertex there are two  vertices at distance $1$ and one vertex at distance $2$.  
The complementary graph $\overline C_4$ has no vertices at distance $2$.

When $n > 4$ every vertex $k$ of graph $C_n$ has $2$ vertices at distance $2$
(e.g., $k+2$  and $k-2$). The total number of vertices at distance $2$ in $C_n$ is $2n$.
Every vertex $n+k$ of graph $\overline C_n$ is connected to $n-2$ vertices -
$n+1$, $n+2$,...,$n+k-2$ and $n+k+2$,...,$2n$. Vertex $n+k$
is at distance $2$ only to vertices  $n+k-1$  and  $n+k+1$. The total number of 
vertices at distance $2$ in $\overline C_n$ is also $2n$.
 Using Theorem 2 we receive:
\begin{t12}
The closeness of graph $C_n \overline{C_n}$ is:
\begin{equation}
\label{eq19}
C(C_n \overline{C_n}) = \left \{
  \begin{array}{lr}
    n / 8 +  (9n^2 -n) / 8   = 9n^2 / 8 = 18,  \quad if \quad n =4,\\
   4n / 8  + (9n^2 - n  / 8) = (9n^2 + 3n ) / 8, 
\quad if \quad  n \ge 5.\\
  \end{array}
\right .
\end{equation}
\end{t12}

To find the residual closeness we must compare all the closenesses 
received by removing a link. In Appendix C is proven:
\begin{t13}
The residual closeness of graph  $C_n \overline{C_n}$ is:
\begin{equation}
\label{eq20}
R(C_n \overline{C_n}) = \left \{
  \begin{array}{lr}
     C(C_4 \overline{C_4})  -15 / 8  = 16.625,  \quad if \quad n =4,\\
     C(C_5 \overline{C_5})  -15 / 8   = 28.125, \quad if \quad n = 5,\\
     C(C_6 \overline{C_6})  - (2n+5) / 8  = 40.625, \quad if \quad n = 6,\\
     C(C_7 \overline{C_7})  - (2n+5) / 8  = 55.375, \quad if \quad n = 7,\\
     C(C_n \overline{C_n}) - (3n  -2) / 8 = (9n^2  + 2) / 8, \quad if 
\quad  n \ge 8.\\
  \end{array}
\right .
\end{equation}
\end{t13}

When  $n=4$ the residual closeness is achieved by deleting link $(1,n+1)$.

When  $n=5$ the residual closeness is achieved by deleting any link.

When  $n \ge 6$ the residual closeness is achieved by deleting link $(1,n+1)$ .

The formula $R(C_n \overline{C_n}) = (9n^2  + 2) / 8$ is also true when  $n=7$.

\quad

To find the additional closeness we must compare all the closenesses 
received by adding a link. In Appendix D is proven:

\begin{t14}
The additional closeness of graph  $C_n \overline{C_n}$ is:
\begin{equation}
\label{eq21}
A(C_n \overline{C_n}) = \left \{
  \begin{array}{lr}
     C(C_4 \overline{C_4})  +1.25  = 19.25,  \quad if \quad n =4,\\
     C(C_5 \overline{C_5})  +0.5  = 30.5, \quad if \quad n = 5,\\
     C(C_6 \overline{C_6})  +1 = 43.75, \quad if \quad n = 6,\\
     C(C_7 \overline{C_7})  +1.25  = 59.0, \quad if \quad n = 7,\\
     C(C_n \overline{C_n}) + 14 / 8 =(9n^2 + 3n+14) / 8, \quad if 
\quad  n \ge 8.\\
  \end{array}
\right .
\end{equation}
\end{t14}

The additional closeness when $n=4$ is
achieved by adding link $(n+1,n+2)$ or link $(n+1,2n)$.

The additional closeness when $n=5$ is achieved by adding any link.

The additional closeness when $n=6$ is achieved by adding link  $(1,3)$. 

The additional closeness when $n=7$ is achieved by adding  link  $(1,4)$. 

When  $n \ge 8$ the additional closeness  can be achieved by adding
any link  $(1,5+k)$, where $k = \{0, 1,.., n-8\}$.

\section{Conclusion}

Evaluating vulnerability and growth potential is critical when analyzing real-world networks.
Dividing a graph's residual closeness by its original closeness yields a normalized
residual closeness - indicator of its vulnerability.
Normalized additional closeness - defined as the ratio of additional closeness to original closeness - serves as a measure of the graph's growth potential.

In this paper, we compute the closeness of both complementary prism graphs and the Cartesian product of graph $G$ and $K_2$.
In complementary prism graphs, closeness does not depend on the number of edges, but rather on the number of vertices at distance  $2$.
This study also determines the residual and additional closeness for the complementary prisms of four basic graph classes—specifically complete, star, path, and cycle graphs.

\section{Appendix A. Proof of Theorem 10.}

\begin{proof}
To find the residual closeness of graph $P_n \overline{P_n}$ we have to compare all the closenesses received by removing a link. 

\quad 

 \quad  \textbf{CASE 1: n=3} 

Deleting link $(1,2)$ will change distances:

\quad     - $d(1,2)$ from $1$ to $4$  (the new shortest path is  $(1, n+1, n+3, 3, 2)$), 

\quad      - $d(1,3)$ from $2$ to $3$ (the new shortest path is  $(1, n+1, n+3, 3)$),

\quad     - $d(2,n+1)$ from $2$ to $3$ (the new path is  $(2, 3, n+3, n+1)$),

\quad   - $d(1,n+2)$ from $2$ to $5$ (the new path is  $(1, n+1, n+3, 3, 2, n+2)$),

\quad   -$d(n+1,n+2)$ from $3$ to $4$  (the new path is  $(n+1, n+3, 3,  2, n+2)$).

All other distances remain the same.
The difference in closeness $\Delta C$ is:
\[
\Delta C =  2 \left( 2^{-1}-2^{-4} \right )
 +4 \left(2^{-2}-2^{-3} \right ) 
 +2 \left(2^{-2}-2^{-5} \right ) 
 +2 \left( 2^{-3}-2^{-4} \right ) 
=  31 / 16.
\]

Deleting link $(1, n+1)$ will change distances:   $d(1,n+1)$ from $1$ to $4$,
$d(1,n+3)$ from $2$ to $3$,
 $d(2,n+1)$ from $2$ to $3$,
and $d(n+1,n+2)$ from $3$ to $4$.
The difference in closeness $\Delta C$ is:
\[
\Delta C =  2 \left(2^{-1}-2^{-4}  \right )
 +4 \left( 2^{-2}-2^{-3}  \right ) 
 +2 \left( 2^{-3}-2^{-4}  \right ) 
= 3 / 2.
\]

Deleting link $(2, n+2)$ will make vertex $n+2$ isolated.
The closeness of vertex $n+2$ is:
\[
C(n+2) =    2^{-1} + 2 \cdot 2^{-2}  + 2 \cdot  2^{-3} = 5 / 4.
\]
The difference in closeness  is $\Delta C= 2  C (n+2) = 2.5$.

Deleting link $(n+1, n+3)$ will change distance 
$d(n+1,n+3)$ from $1$ to $4$ and  distances 
 $d(1,n+3)$ and $d(3,n+1)$ from $2$ to $3$:
\[
\Delta C =  2 \left( 2^{-1}-2^{-4} \right ) +4 \left(2^{-2}-2^{-3} \right ) =  11 / 8.
\]

When \textbf{$n=3$} the biggest decrement in closeness is when
deleting link $(2, n+2)$ and make vertex $n+2$ isolated:
\[
R(P_3 \overline{P_3})   =  C(P_3 \overline{P_3}) - 2.5 = 7.5.
\]

\quad 

 \quad  \textbf{CASE 2: n=4} 

Deleting link $(1,2)$ will change  distance $d(1,2)$ from $1$ to $4$
and  distances $d(1,3)$, $d(1,n+2)$, and  $d(2,n+1)$
from $2$ to $3$.  $\Delta C$ is:
\[
\Delta C =  2 \left( 2^{-1}-2^{-4} \right ) +6 \left(2^{-2}-2^{-3} \right ) =  13 / 8.
\]

Deleting link $(2,3)$ will change distance $d(2,3)$ from $1$ to $4$,
and  distances $d(2,4)$,  $d(1,3)$,  $d(2,n+3)$, and 
$d(3,n+2)$ from $2$ to $3$. $\Delta C$ is:
\[
\Delta C =  2 \left(2^{-1}-2^{-4}  \right ) +8 \left( 2^{-2}-2^{-3}  \right ) = 15 / 8.
\]

Deleting link $(1, n+1)$ will change  distance 
$d(1,n+1) $ from $1$ to $4$ and the distance
 $d(1,n+3)$, $d(1,n+4)$, and $d(2,n+1)$ from $2$ to $3$ - $\Delta C = 13 / 8$.

Deleting link $(2, n+2)$ will change distance 
  $d(2,n+2)$ from $1$ to $4$, and distances
 $d(2,n+4)$, $d(1,n+2)$, and $d(3,n+2)$ from $2$ to $3$ - $\Delta C = 13 / 8$.

Deleting link $(n+1, n+3)$ will change distance $d(n+1,n+3)$ from $1$ to $4$,
and  distances $d(1,n+3)$, $d(3,n+1)$, and $d(n+3,n+4)$ from $2$ to $3$.
The difference in closeness is also $\Delta C = 13 / 8$.

Deleting link $(n+1, n+4)$ will change distance 
 $d(n+1,n+4)$ from $1$ to $4$,  and  distances
$d(1,n+4)$, $d(4,n+1)$, $d(n+1,n+2)$, and
 $d(n+3,n+4)$ from $2$ to $3$.
The difference in closeness is $\Delta C= 15 / 8$.

The biggest decrement in closeness is when
deleting link $(2, 3)$ or link $(n+1, n+4)$. The residual closeness when \textbf{$n=4$} is:
\[
R(P_4 \overline{P_4})   =  C(P_4 \overline{P_4}) - 15 / 8= 16.625.
\]

\quad  

 \quad  \textbf{CASE 3: n $\ge$ 5} 

Deleting link $(1,2)$ will change distance  $d(1,2)$ from $1$ to $4$,
and distances  $d(1,3)$, $d(2,n)$, and
$d(1,n+2)$ from $2$ to $3$ - $\Delta C = 13 / 8$.

Deleting link $(2,3)$ will change distance  $d(2,3)$ from $1$ to $4$,
and distances $d(1,3)$, $d(2,4)$,$d(2,n+3)$, and
  $d(3,n+2)$ from $2$ to $3$ - $\Delta C = 15 / 8$.

Deleting link $(1,n+1)$ will change distance 
$d(1,n+1)$ from $1$ to $4$, distances $d(1,n+3)$, $d(2,n+1)$, and 
$d(1,n+k)$ where $k=\{4,..,n\}$  (the new shortest path is  $(1, 2, n+2, n+k)$)
 from $2$ to $3$, and distance
 $d(1,n-k)$ where $k=\{0,..,n-5\}$   (the new shortest path is  $(1, 2, n+2, 2n-k, n-k)$)  
from $3$ to $4$.
The difference in closeness $\Delta C$ is:
\[
\Delta C =  2 \left( 7 / 16 \right )
 +2(n-1) \left( 1 / 8 \right ) 
 +2(n-4) \left(1 / 16 \right ) 
=  (3n+1) / 8.
\]

Deleting link $(2,n+2)$ will change distance 
 $d(2,n+2)$ from $1$ to $4$, distances
 $d(1,n+2)$,  $d(3,n+2)$ , and $d(2,n+k)$ where $k=\{4,..,n\}$
 from $2$ to $3$,  and distance
$d(2,n-k)$ where $k=\{0,..,n-6\}$
from $3$ to $4$. $\Delta C$ is:
\[
\Delta C =  2 \left( 7 / 16 \right )
 +2(n-1) \left( 1 / 8 \right ) 
 +2(n-5) \left(1 / 16 \right ) =  3n / 8.
\]

Deleting link $(3,n+3)$ will change distance  $d(3.n+3)$ from $1$ to $4$,
 distances $d(2.n+3)$, $d(4.n+3)$,
and $d(3.n+k)$ where $k=\{4,..,n\}$   from $2$ to $3$,
and distance $d(3, n-k)$ where $k=\{0,..,n-7\}$ 
from $3$ to $4$:
\[
\Delta C =  2 \left(  7 / 16  \right )
 +2(n-1) \left( 1 / 8  \right ) 
 +2(n-7) \left( 1 / 16  \right ) 
=  (3n-1) / 8.
\]
Each time we remove the link $(k,n+k)$ while incrementing $k$ by $1$ (moving toward the center of the path), the difference in closeness decreases by $1 / 8$.

Deleting link $(n+1,n+3)$ will change distance $d(n+1.n+3)$ from $1$ to $2$,
and  distances $d(3.n+1)$, $d(1.n+3)$, and
$d(n+3.n+4)$ from $2$ to $3$:
\[
\Delta C =  2 \left( 2^{-1}-2^{-2} \right )
 +6 \left( 2^{-2}-2^{-3} \right ) =  1.25.
\]

The complementary graph $\overline P_n$  is well linked -
it misses only $n-1$ links from $n(n-1) / 2$ links.
Every time we delete a link from it the difference in closeness is
maximum $1.5$.

The maximal decrement in closeness $(3n+1) / 8$ is when deleting links $(1, n+1)$ or $(n,2n)$. This finishes the proof of Theorem 10.
\end{proof}

\section{Appendix B. Proof of Theorem 11.}

\begin{proof}
To find the additional closeness of graph $P_n \overline{P_n}$ we must compare all the closenesses received by adding a link.

\quad 

 \quad  \textbf{CASE 1: n=3} 

Adding link $(1,n)$ will change distance  $d(1,n)$ from $2$ to $1$.
All other distances remain the same.
The difference in closeness is $\Delta C  = 0.5$.

Adding link $(1,n+2)$ will change distance   $d(1,n+2)$ from $2$ to $1$ and
 distance  $d(n+1,n+2)$ from $3$ to $2$. 
All other distances remain the same.
\[
\Delta C =  2 \left( 2^{-1}-2^{-2} \right )
 +2 \left( 2^{-2}-2^{-3} \right ) =  0.75.
\]

Adding link $(1,2n)$ will change  distance $d(1,2n)$ from $2$ to $1$. 
The difference in closeness is $\Delta C = 0.5$.

Adding link $(2,2n)$ will change distance $d(2,2n)$ from $2$ to $1$ 
and distance  $d(n+2,2n)$ from $3$ to $2$. 
The difference in closeness is $\Delta C = 0.75$.

Adding link $(n+1,n+2)$ will change distance $d(n+1,n+2)$ from $3$ to $1$ 
and distance $d(n+2,2n)$ from $3$ to $2$. 
All other distances remain the same.
\[
\Delta C =  2 \left( 2^{-1}-2^{-3} \right )
 +2 \left( 2^{-2}-2^{-3} \right ) =  1.
\]

This is the biggest increment in closeness and the additional closeness of graph 
$P_3 \overline{P_3}$ is:
\[
A(P_3 \overline{P_3}) = C(P_3 \overline{P_3}) + 1 = 11.
\]

\quad 

 \quad  \textbf{CASE 2: n $\ge$ 4} 

Adding link $(n+1,n+2)$ when $n =4$ will change distance $d(n+1,n+2)$ from $2$ to $1$ and  distance  $d(n+2.n+3)$ from $3$ to $2$ -
$\Delta C= 0.75$.

When $n \ge 5$ the only changed distance is  $d(n+1,n+2)$ from $2$ to $1$:  $\Delta C = 0.5$.

When $n  =4$, adding link $(n+2,n+3)$ will change  distance  $d(n+2,n+3)$  from $3$ to $1$ - $\Delta C = 0.75$.
When $n >4$, adding link $(n+2,n+3)$ will  change is from $2$ to $1$ - $\Delta C = 0.5$.

Adding link $(1,n+k)$, $k=\{2,..,n-1\}$ will change the distance $d(1,n+k)$  from $2$ to $1$ -  $\Delta C = 0.5$. 

Adding link $(1,2n)$ will change the distance $(1,2n)$  from $2$ to $1$ and  the distance   $(1,n)$  from $3$ to $2$ - $\Delta C = 0.75$.

In a similar way, adding link $(k,n+m)$, where $k=\{2,..,n-1\}$,  $m \ne k$, and $m=\{1,..,n\}$  will lead to $\Delta C = 0.5$ or $\Delta C = 0.75$.

Adding link $(k,m)$, where $k,m =\{1,..,n\}$ needs more attention.

Adding link $(1,3)$ will change distance  $d(1,3)$  from $2$ to $1$ and  distance $d(1,4)$  from $3$ to $2$ - $\Delta C = 0.75$.

When $n =4$   adding link $(1,4)$  will change  distance  $d(1,4)$  from $3$ to $1$ - again $\Delta C = 0.75$. The additional closeness when $n =4$ is:
\[
A(P_4 \overline{P_4}) = C(P_4 \overline{P_4}) + 0.75 = 19.25,
\]
achieved by adding links $(1,3)$, $(1,4)$, etc.

Adding link $(1,4)$,  when $n \ge 5$, will change distance  $d(1,4)$  from $3$ to $1$ and  distance 
 $d(1,5)$  from $3$ to $2$ -  $\Delta C = 1$.

Adding link $(2,4)$,  when $n \ge 5$,  will change distance $d(2,4)$  from $2$ to $1$ and 
 distances $d(1,4)$ and $d(2,5)$ from $3$ to $2$:
\[
\Delta C =  2 \left( 2^{-1}-2^{-2} \right )
 +4 \left( 2^{-2}-2^{-3} \right ) = 1.
\]

However adding link $(1,5)$, when $n =5$,   will change distance $d(1,5)$  from $3$ to $1$ and   distances $d(1,4)$ and  $d(2,5)$ from $3$ to $2$:
\[
\Delta C =  2 \left( 2^{-1}-2^{-3} \right )
 +4 \left( 2^{-2}-2^{-3} \right ) = 1.25.
\]

This is the biggest increment in closeness when $n =5$:
\[
A(P_5 \overline{P_5}) = C(P_5 \overline{P_5}) + 1.25 = 30.5.
\]

Adding link $(1,5)$, when $n =6$,  will change distance $d(1,5)$  from $3$ to $1$
and  distances   $d(1,4)$,  $d(1,6)$, and   $d(2,5)$
 from $3$ to $2$:
\[
\Delta C =  2 \left( 2^{-1}-2^{-3} \right )
 +6 \left( 2^{-2}-2^{-3} \right ) = 1.5.
\]
When $n =6$ the biggest increment is provided  again by adding link $(1,5)$.
\[
A(P_6 \overline{P_6}) = C(P_6 \overline{P_6}) + 1.5 = 43.5.
\]

When $n \ge 7$ adding link $(1,5)$, or $(1,6)$, or $(2,7)$  will give $\Delta C = 1.5$, while
adding link $(2,5)$  or link $(1,7)$,  will give $\Delta C = 1.25$.

Adding link $(2,6)$ will change distance $d(2,6)$
from  $3$ to $1$  and distances $d(2,5)$, $d(2,7)$, $d(1,6)$, and $d(3,6)$
from  $3$ to $2$:
\[
\Delta C =  2 \left( 2^{-1}-2^{-3} \right )
 +8 \left( 2^{-2}-2^{-3} \right ) = 1.75.
\]

When $n  \ge 7$ the maximal increment is given by
adding link $(2,6)$: 
\[
A(P_n \overline{P_n}) = C(P_n \overline{P_n}) + 1.75=  (9n^2 + 3n +8) / 8.
\]
This finishes the proof of Theorem 11.
\end{proof}

\quad

\section{Appendix C. Proof of Theorem 13.}

\begin{proof}
To find the residual closeness of graph $C_n \overline{C_n}$ we must compare 
all the closenesses received by removing a link. 

\quad 

 \quad  \textbf{CASE 1: n=4} 

Deleting link $(2,3)$ will change distance 
$d(2,3)$ from $1$ to $3$,
distances $d(2,n+3)$ and $d(3,n+2)$ from $2$ to $3$,
and distance $d(n+2,n+3)$ from $3$ to $4$.
The difference in closeness $\Delta C$ is:
\[
\Delta C =  2 \left( 2^{-1}-2^{-3} \right )
 +4 \left( 2^{-2}-2^{-3} \right )  +2 \left( 2^{-3}-2^{-4} \right ) = 11 / 8.
\]

Deleting link $(1,n+1)$ will change distance 
$d(1,n+1)$ from $1$ to $4$,
distances $d(1,n+3)$, $d(2,n+1)$, and
 $d(n,n+1)$ from $2$ to $3$,
and distances  $d(n+1,n+2)$ and  
$d(n+1,2n)$ from $3$ to $4$.
The difference in closeness is:
\[
\Delta C =  2 \left( 2^{-1}-2^{-4} \right )
 +6 \left( 2^{-2}-2^{-3} \right )  +4 \left( 2^{-3}-2^{-4} \right ) = 15 / 8.
\]

Deleting link $(n+1,n+3)$ will change distance $d(n+1,n+3)$ from $1$ to $4$, and distances
 $d(1,n+3)$ and $d(3,n+1)$ from $2$ to $3$ - $\Delta C = 11 / 8$.

When  $n=4$ the residual closeness is $R(C_4 \overline{C_4})=16.125 $
with $\Delta C = 15 / 8$,
achieved by deleting link $(1,n+1)$.

\quad 

 \quad  \textbf{CASE 2: n=5} 

Deleting link $(2,3)$ will change distance 
$d(2,3)$ from $1$ to $4$, and distances
$d(1,3)$,  $d(2,4)$,  $d(2,n+3)$, and
$d(3,n+2)$ from $2$ to $3$.
The difference in closeness is also $\Delta C = 15 / 8$.

Deleting link $(1,n+1)$ will change distance 
 $d(1,n+1)$ from $1$ to $4$, and distances
$d(1,n+3)$, $d(2,n+1)$, $d(1,n+3)$, and
 $d(n,n+1)$ from $2$ to $3$.
The difference in closeness is again $\Delta C = 15 / 8$.

Deleting link $(n+1,n+3)$ will change distance 
$d(n+1,n+3)$ from $1$ to $4$,
and distances $d(1,n+3)$, $d(3,n+1)$, $d(n+1,2n)$, and
$d(n+3,n+4)$ from $2$ to $3$.
The difference in closeness is also $\Delta C = 15 / 8$.

When  $n=5$ the residual closeness is $R(C_5 \overline{C_5})= 28.125$ with  $\Delta C =1.875$,
achieved by deleting any link.

\quad  

 \quad  \textbf{CASE 3: n = 6} 

Deleting link $(2,3)$ will change distance 
 $d(2,3)$ from $1$ to $4$, and distances 
 $d(1,3)$,  $d(2,4)$,  $d(2,n+3)$, and
 $d(3,n+2)$ from $2$ to $3$.
The difference in closeness is again $\Delta C = 15 / 8$.

Deleting link $(1,n+1)$ will change distance 
$d(1,n+1)$ from $1$ to $4$, and distances
$d(2,n+1)$, $d(n,n+1)$, and  
 $d(1,n+k)$,  $k= \{3,.., n-1 \}$
(the new shortest path is  $(1, n, 2n, n+k)$)
  from $2$ to $3$. All other distances remain the same. The difference in closeness $\Delta C$ is:
\[
\Delta C =  2 \left( 2^{-1}-2^{-4} \right )
 +2(n-1) \left( 2^{-2}-2^{-3} \right )  = (2n+5) / 8.
\]

Deleting link $(n+1,n+3)$ will change distance
$d(n+1,n+3)$ from $1$ to $2$, and distances
 $d(1,n+3)$ and $d(3,n+1)$ from $2$ to $3$.
 The difference in closeness $\Delta C$ is:
\[
\Delta C =  2 \left( 2^{-1}-2^{-2} \right )
 +4 \left( 2^{-2}-2^{-3} \right )  = 1.
\]

When  $n=6$ the residual closeness is $R(C_6 \overline{C_6})= 40.625$ with $\Delta C = (2n+5) / 8$, achieved by deleting link $(1,n+1)$.

 \quad  

 \quad  \textbf{CASE 4: n = 7} 

Deleting link $(2,3)$ will change distance
$d(2,3)$ from $1$ to $4$, and distances
  $d(1,3)$, $d(2,4)$, $d(2,n+3)$, and
$d(3,n+2)$ from $2$ to $3$.
The difference in closeness is $\Delta C = 15 / 8$.

Deleting link $(1,n+1)$ will change distance 
$d(1,n+1)$ from $1$ to $4$, and distances
$d(2,n+1)$, $d(n,n+1)$, and 
 $d(1,n+k)$,  $k= \{3,.., n-1 \}$, 
(the new shortest path is  $(1, n, 2n, n+k)$ or  $(1, 2, n+2, n+k)$)
from $2$ to $3$:
\[
\Delta C =  2 \left( 2^{-1}-2^{-4} \right )
 +2(n-1) \left( 2^{-2}-2^{-3} \right )  = (2n+5) / 8.
\]

Deleting link $(n+1,n+3)$ will change distance
$d(n+1,n+3)$ from $1$ to $2$, and distances
$d(1,n+3)$,  $d(3,n+1)$ from $2$ to $3$ - $\Delta C = 1$.

When  $n=7$ the residual closeness is
 $R(C_6 \overline{C_6})=55.375$ with $\Delta C = (2n+5) / 8$,
achieved by deleting link $(1,n+1)$ .

 \quad

 \quad  \textbf{CASE 4: n $\ge$ 8} 

Deleting link $(2,3)$ will change distance
 $d(2,3)$ from $1$ to $4$, and distances
 $d(1,3)$, $d(2,4)$, $d(2,n+3)$, and
$d(3,n+2)$ from $2$ to $3$ -  $\Delta C = 15 / 8$.

Deleting link $(1,n+1)$ will change  distance 
 $d(1,n+1)$ from $1$ to $4$,  distances
$d(1,5+k)$,  $k= \{0,.., n-8 \}$, 
(the new shortest path is  $(1, n, 2n, n+k)$) from $3$ to $4$,
and distances $d(2,n+1)$,  $d(n,n+1)$, and 
$d(1,n+k)$,  $k= \{3,.., n-1 \}$
(the new shortest path is  $(1, n, 2n, n+k)$  or  $(1, 2, n+2, n+k)$)
 from $2$ to $3$.
The difference in closeness $\Delta C$ is:
\[
\Delta C =  2 \left( 7 /16 \right )
 +2(n-1) \left( 1 / 8 \right ) +2(n-7) \left( 1 / 16 \right )  = (3n-2) / 8.
\]
Deleting link $(n+1,n+3)$ will change distance 
$d(n+1,n+3)$ from $1$ to $2$, and distances
$d(1,n+3)$ and $d(3,n+1)$ from $2$ to $3$ -
 $\Delta C =1$.

When  $n \ge 8$ the residual closeness is $R(C_n \overline{C_n}) = (9n^2+2) / 8$,
achieved by deleting link $(1,n+1)$  with $\Delta C = (3n-2) / 8$.
This finishes the proof.
\end{proof}

\section{Appendix D. Proof of Theorem 14.}

\begin{proof}
To find the additional closeness of graph $C_n \overline{C_n}$ we must compare all the closenesses received by adding a link. 

\quad 

 \quad  \textbf{CASE 1: n=4} 

Adding link $(1,3)$ will change  distance  $d(1,3)$ from $2$ to $1$
All other distances remain the same. The difference in closeness is $\Delta C = 0.5$.

Adding link $(1,n+2)$ will change distance $d(1,n+2)$ from $2$ to $1$,
and  $d(n+1,n+2)$ from $3$ to $2$.
 The difference in closeness $\Delta C$ is:
\[
\Delta C =  2 \left( 2^{-1}-2^{-2} \right )
 +2\left( 2^{-2}-2^{-3} \right )  = 0.75.
\]

Adding link $(1,n+3)$ will change distance $d(1,n+3)$ from $2$ to $1$.
All other distances remain the same. The difference in closeness $\Delta C = 0.5$.

Adding link $(n+1,n+2)$ will change distance $d(n+1,n+2)$ from $3$ to $1$,
and distances $d(n+1,2n)$, and 
$d(n+2,n+3)$ from $3$ to $2$:
\[
\Delta C =  2 \left( 2^{-1}-2^{-3} \right )
 +4\left( 2^{-2}-2^{-3} \right )  = 1.25.
\]
By adding link $(n+1,n+2)$ we achieve
the additional closeness:
\[
A(C_4 \overline{C_4}) = C(C_4 \overline{C_4}) + 1.25 = 19.25.
\]

\quad 

 \quad  \textbf{CASE 2: n=5} 

Adding any link (e.g., $(1,3)$ , $(1,n+2)$, $(1,n+3)$, or $(n+1,n+2)$) 
will change the distance between its vertices from 2 to 1.
All other distances remain the same. The difference in closeness is $\Delta C=0.5$.
The additional closeness is:
\[
A(C_5 \overline{C_5}) = C(C_5 \overline{C_5}) + 0.5 = 30.5.
\]

\quad  

 \quad  \textbf{CASE 3: n=6} 

Adding link $(1,3)$ will change distance $d(1,3)$ from $2$ to $1$,
and distances $d(1,4)$, and $d(3,6)$ from $3$ to $2$.
The difference in closeness $\Delta C$ is:
\[
\Delta C =  2 \left( 2^{-1}-2^{-2} \right )
 +4\left( 2^{-2}-2^{-3} \right )  = 1.
\]

Adding link $(1,4)$ will change distance  $d(1,4)$ 
from $3$ to $1$ -  $\Delta C = 0.75$.

Adding link $(1,n+4)$ will change distance  $d(1,n+4)$ from $2$ to $1$
and distance  $d(1,4)$ from $3$ to $2$.
The difference in closeness is $\Delta C = 0.75$.

Adding link $(1,n+2)$ or $(1,n+3)$ or $(n+1,n+2)$ 
will change the distance between its vertices from 2 to 1.
The difference in closeness is $\Delta C=0.5$.

By adding  link  $(1,3)$  we achieve the additional closeness:
\[
A(C_6 \overline{C_6}) = C(C_6 \overline{C_6}) + 1= 43.75.
\]

\quad  

 \quad  \textbf{CASE 4: n=7} 

Adding link $(1,3)$ will change  distance 
$d(1,3)$ from $2$ to $1$ and distances
$d(1,4)$ and $d(3,7)$ from $3$ to $2$.
The difference in closeness is $\Delta C = 1$.

Adding link $(1,4)$ will change  distance
 $d(1,4)$ from $3$ to $1$ and distances
$d(1,5)$ and $d(4,7)$ from $3$ to $2$.
 The difference in closeness $\Delta C$ is:
\[
\Delta C =  2 \left( 2^{-1}-2^{-3} \right )
 +4\left( 2^{-2}-2^{-3} \right )  = 1.25.
\]

Adding link $(1,n+2)$ or $(1,n+3)$ or $(n+1,n+2)$ 
will change the distance between its vertices from 2 to 1.
The difference in closeness is $\Delta C=0.5$.

Adding link $(1,n+4)$ will change distance $d(1,n+4)$ from $2$ to $1$
and the distance $d(1,4)$ from $3$ to $2$.
The difference in closeness is $\Delta C = 0.75$.

By adding  link  $(1,4)$  we achieve the additional closeness:
\[
A(C_7 \overline{C_7}) = C(C_7 \overline{C_7}) + 1.25 = 59.
\]

\quad  

 \quad  \textbf{CASE 5: n $\ge$ 8} 

Adding link $(1,3)$ will change distance 
$d(1,3)$ from $2$ to $1$ and distances
 $d(1,4)$ and  $d(3,8)$ from $3$ to $2$.
The difference in closeness is $\Delta C = 1$.

Adding link $(1,4)$ will change distance 
$d(1,4)$ from $3$ to $1$, and distances
$d(1,5)$ and $d(4,8)$ from $3$ to $2$.
The difference in closeness is $\Delta C=1.25$.

Adding link $(1,5)$ will change distance 
 $d(1,5)$ from $3$ to $1$ and distances
$d(1,4)$, $d(1,6)$, $d(5,n)$, and $d(2,5)$ from $3$ to $2$:
\[
\Delta C =  2 \left( 2^{-1}-2^{-3} \right )
 +8 \left( 2^{-2}-2^{-3} \right )  = 1.75.
\]

When  $n > 8$ the same $\Delta C = 1.75$ could be achieved by adding
links  $(1,5+k)$, where $5+k \le n-3$ (or $k \le n-8$).

Adding link $(1,n+2)$ or $(1,n+3)$ or $(n+1,n+2)$ 
will change the distance between its vertices from 2 to 1.
The difference in closeness is $\Delta C=0.5$.

Adding link $(1,n+k)$,  $k=\{4,5\}$ will change distance  $d(1,n+k)$ from $2$ to $1$
and distance  $d(1,k)$ from $3$ to $2$.
The difference in closeness is $\Delta C = 0.75$.

when  $n \ge 8$ the additional closeness is:
\[
A(C_n \overline{C_n}) = C(C_n \overline{C_n}) + 1.75 = (9n^2 + 3n+14) / 8,
\]
achieved by adding  links  
 $(1,5+k)$, where $k = \{0, 1,.., n-8\}$. This finishes the proof of Theorem 14.
\end{proof}

\end{document}